\documentclass[sigconf,nonacm]{acmart}
\AtBeginDocument{%
  }

\usepackage{siunitx}
\usepackage{multirow}

\begin{document}

\title{Evaluating and Improving Search Relevance in Two-sided Marketplaces with Human-Aligned Multimodal LLMs}
\titlenote{Accepted to SIGIR-AP 2026.}

\author{David Blincoe}
\authornote{These authors contributed equally to this research.}
\email{dblincoe@etsy.com}
\orcid{0009-0004-5806-4266}
\affiliation{%
  \institution{Etsy, Inc.}
  \city{Brooklyn}
  \state{NY}
  \country{USA}
}

\author{Oriane Cavrois}
\authornotemark[2]
\email{ocavrois@etsy.com}
\orcid{0009-0002-4505-7978}
\affiliation{%
  \institution{Etsy, Inc.}
  \city{Brooklyn}
  \state{NY}
  \country{USA}
}

\author{Yuqing Zhang}
\authornotemark[2]
\email{yqng.zh@gmail.com}
\orcid{0009-0000-0433-6183}
\affiliation{%
  \institution{Etsy, Inc.}
  \city{Brooklyn}
  \state{NY}
  \country{USA}
}

\author{Orson Adams}
\email{oadams@etsy.com}
\orcid{0009-0006-4874-3454}
\affiliation{%
  \institution{Etsy, Inc.}
  \city{Brooklyn}
  \state{NY}
  \country{USA}
}

\author{Susan Liu}
\email{susanliu@etsy.com}
\orcid{0009-0006-5817-3993}
\affiliation{%
  \institution{Etsy, Inc.}
  \city{Brooklyn}
  \state{NY}
  \country{USA}
}

\author{Congzhe Su}
\email{csu@etsy.com}
\orcid{0009-0004-4225-0056}
\affiliation{%
  \institution{Etsy, Inc.}
  \city{Brooklyn}
  \state{NY}
  \country{USA}
}

\renewcommand{\shortauthors}{Blincoe et al.}

\begin{abstract}
Search relevance in large e-commerce marketplaces is difficult to optimize using engagement signals alone: clicks and purchases are sparse, delayed, and biased toward popular or highly exposed items, while semantic relevance is often subjective and multimodal. We present an end-to-end, production-deployed system for improving search relevance in Etsy's two-sided marketplace using human-aligned multimodal large language models (LLMs). We first align an LLM annotator to expert relevance judgments with curated examples, reasoning-based prompting, and self-consistent inference, enabling scalable relevance labeling in a subjective domain. We then train a multimodal offline teacher on LLM-annotated data and distill its semantic knowledge into a low-latency three-tower student model for online retrieval-stage filtering. Across offline experiments, multimodal signals and rationale supervision consistently improve relevance classification, with gains concentrated on partially relevant and irrelevant cases. In online A/B tests on live production traffic, the deployed student model significantly reduces candidate irrelevance at the retrieval stage and enhances downstream search conversion when leveraged in ranking. These results demonstrate a practical, end-to-end path for integrating aligned multimodal LLMs into industrial search systems under strict real-time serving constraints.
\end{abstract}

\ccsdesc[500]{Information systems~Retrieval models and ranking}
\ccsdesc[500]{Information systems~Recommender systems}
\ccsdesc[300]{Computing methodologies~Neural networks}

\keywords{e-commerce search, semantic relevance, large language models, multimodal learning, knowledge distillation}

\maketitle
\vspace{-0.5em}
\section{Introduction}

As a global marketplace for unique and creative goods, Etsy connects millions of buyers and sellers across a highly diverse inventory spanning styles, fandoms, materials, and aesthetics. Etsy Search plays a critical role in this ecosystem by surfacing listings that best align with a user’s intent. Semantic relevance, defined as the degree to which a retrieved listing matches the underlying intent, core attributes, and implicit constraints of a query beyond surface-level keyword overlap, is a primary determinant of search quality and marketplace health.

In practice, relevance in large-scale search systems is often inferred indirectly from user engagement signals such as clicks, add-to-cart events, and purchases. While these signals reflect real user behavior, they are sparse, delayed, and systematically biased toward popular, inexpensive, or highly exposed items. Models trained primarily on engagement therefore risk conflating popularity with semantic relevance, leading to suboptimal retrieval and ranking, especially for long-tail queries and niche creative products that are central to Etsy’s marketplace.

A key challenge in improving semantic relevance is the acquisition of high-quality labels. Explicit relevance judgments from human annotators provide a more direct signal of intent alignment, but they are costly to obtain at scale and inherently subjective, particularly in creative marketplaces where relevance depends on nuanced interpretations of style, craftsmanship, and thematic intent. These factors make it difficult to construct reliable, consistent ground truth data suitable for both training and evaluation.

Recent advances in large language models (LLMs) suggest a promising alternative: LLMs can approximate human relevance judgments with high fidelity when properly guided~\cite{ref29,ref31,ref35}. While prior work establishes that LLMs can generate effective relevance labels~\cite{ref26,ref40}, deploying such models in subjective, multimodal marketplaces under real-time serving constraints remains challenging. In this work, we present an end-to-end industrial integration: an LLM reasoning annotator calibrated to expert judgments supervises a fine-tuned multimodal teacher, which is distilled into an asymmetric three-tower student model deployed live for listing filtering and downstream ranking.

\begin{figure}[h]
  \centering
  \includegraphics[width=0.95\linewidth]{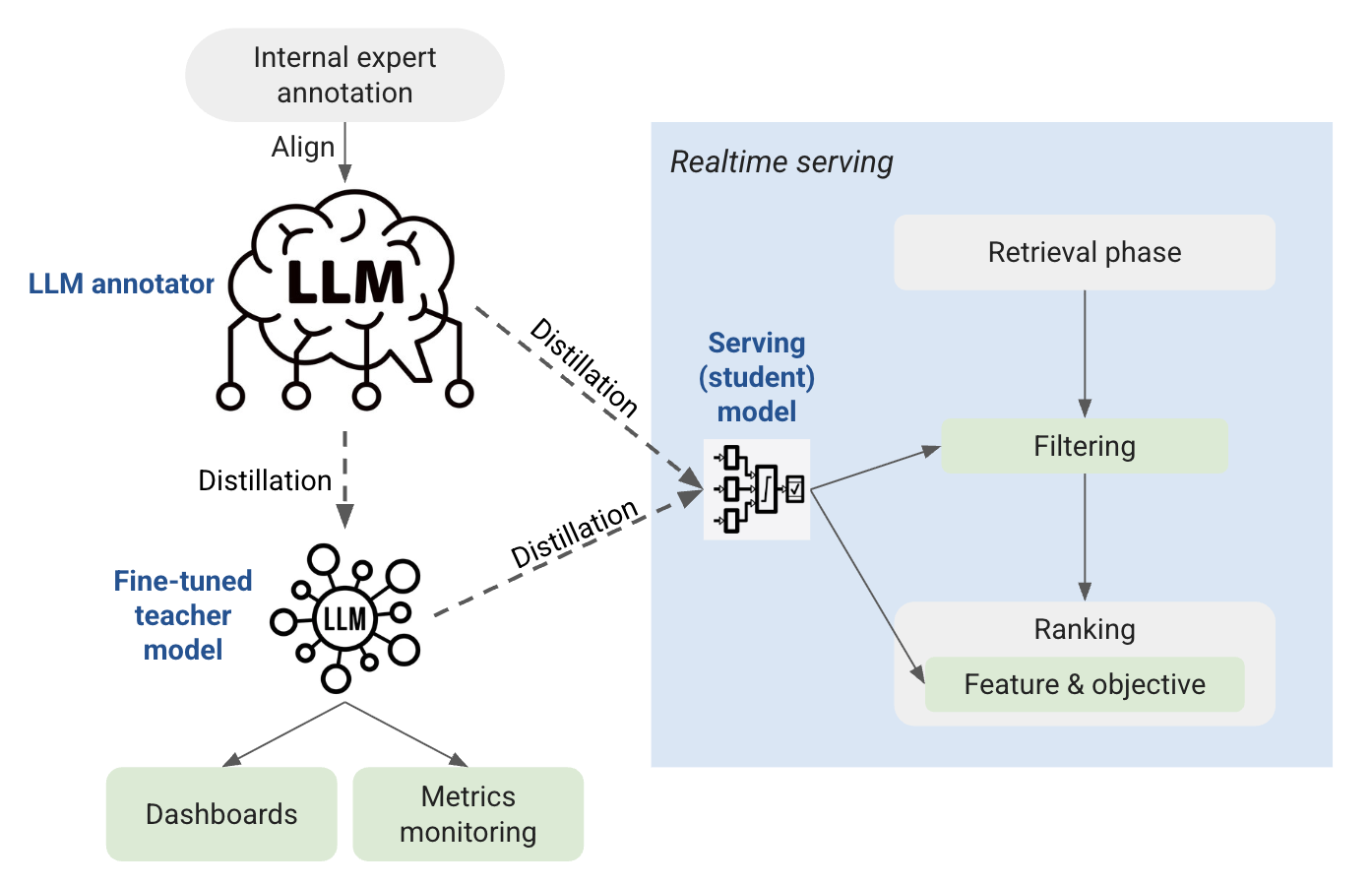}
  \caption{Overview of the multi-stage relevance modeling and application framework}
  \Description{Overview diagram of the multi-stage relevance modeling and application framework.}
  \label{fig:overview}
  \vspace{-1em}
\end{figure}
We present a multi-stage relevance modeling framework that integrates human-aligned LLM annotation, multimodal relevance learning, and efficient online deployment (Figure~\ref{fig:overview}). In this work, human alignment refers specifically to alignment with expert relevance judgments on a curated evaluation set, rather than an attempt to model universal or population-level notions of relevance. First, we align an LLM annotator to Etsy’s internal relevance definitions using expert-curated examples for few-shot prompting, chain-of-thought reasoning, and self-consistency voting. This aligned annotator produces relevance labels that closely match expert judgments and enables large-scale data augmentation. Second, we train a multimodal offline teacher model using LLM-annotated data, incorporating both textual and visual listing information and explicitly supervising the model with rationales generated by the annotator. Third, we distill the teacher’s semantic knowledge into a lightweight, multi-tower student model designed to meet strict latency constraints for real-time search serving.

Visual information plays a particularly important role in this setting: users often evaluate listings based on appearance, material, and aesthetic details that are not fully captured by text alone. We therefore systematically evaluate how raw images and LLM-generated visual descriptions contribute to relevance modeling across both teacher and student models. Through controlled ablations, we demonstrate that visual signals consistently improve relevance classification, especially for distinguishing partially relevant and irrelevant results.

In summary, our work makes the following contributions:
\begin{enumerate}
  \item Human-aligned LLM relevance annotation in a subjective, multimodal domain: We calibrate LLM-based relevance judgments to expert annotations using reasoning, self-consistency, and rich listing context, achieving strong agreement with evaluators in a creative marketplace.
  \item Multimodal relevance modeling with explicit analysis of visual signals: We develop and evaluate relevance models that integrate textual and visual information, and quantify the impact of images and visual descriptions through systematic ablations across annotator, teacher, and student models.
  \item Low-latency production deployment and full-funnel evaluation: We demonstrate a practical path for distilling complex multimodal LLM supervision into a low-latency student model, achieving synchronous candidate filtering ($<$25~ms p90 model inference latency; $<$250~ms end-to-end serving) and ranking improvements across live Etsy search traffic.
\end{enumerate}

\section{Related Work}

\textbf{Relevance Modeling for Product Search.} Product search differs from traditional information retrieval because relevance depends not only on lexical matching but also on semantic attributes such as category, brand, style, price, and visual appearance. Early learning-to-rank systems combined textual features with behavioral signals including clicks, add-to-cart events, purchases, and revenue~\cite{ref1}. However, engagement signals are imperfect supervision because they are influenced by position bias, presentation, and popularity rather than semantic relevance~\cite{ref2,ref3}. Product-search benchmarks such as ESCI therefore explicitly model graded relevance, distinguishing exact matches, substitutes, complements, and irrelevant products~\cite{ref4}.

Neural retrieval addressed lexical mismatch through distributed semantic representations. Early representation-based models such as DSSM~\cite{ref5} and later sentence embedding methods including Sentence-BERT~\cite{ref6} enabled efficient semantic matching in a shared embedding space. Subsequent interaction-based architectures, including DRMM~\cite{ref7}, KNRM~\cite{ref8}, and BERT cross-encoders~\cite{ref9,ref10}, further improved relevance by modeling fine-grained query-document interactions at higher computational cost. Later systems such as ColBERT~\cite{ref11} balance effectiveness and efficiency through late interaction, while industrial product-search systems integrate behavioral signals, graph structure, multi-task learning, and catalog information to improve retrieval robustness under sparse and noisy user feedback~\cite{ref12,ref13,ref14,ref15,ref16,ref17}.

\textbf{Multimodal Relevance Modeling.} Text alone often fails to capture product properties such as style, material, color, and visual appearance. Early work demonstrated that incorporating image representations into learning-to-rank significantly improves product search by capturing semantic information absent from listing text~\cite{ref18}. Subsequent vision-language retrieval models - including FashionBERT~\cite{ref19}, MAKE~\cite{ref20}, and Taobao's multimodal retrieval system~\cite{ref21} - jointly learn textual and visual representations for scalable product retrieval.

More recent work emphasizes that visual relevance is highly query dependent. Adaptive fusion models such as SMAR~\cite{ref22} and Query-LIFE~\cite{ref23} dynamically weight textual and visual evidence according to query intent and product category, while multimodal benchmarks such as SQID~\cite{ref24} demonstrate that images provide complementary relevance information beyond textual metadata. Large-scale production systems from Amazon~\cite{ref25}, multimodal dense retrieval~\cite{ref26}, and unified vision-language retrieval architectures~\cite{ref27} further show that efficient multimodal retrieval can substantially improve retrieval quality while remaining compatible with ANN serving. Together, these studies motivate treating images as first-class evidence for semantic relevance rather than auxiliary features.

\textbf{Large Language Models for Relevance Judgment.} Large language models have recently emerged as powerful relevance judges across retrieval pipelines~\cite{ref28}. Prompted LLMs can perform pointwise, pairwise, and listwise relevance estimation, often approaching expert human assessors when properly calibrated~\cite{ref29}, although prompt sensitivity and evaluation bias remain important concerns~\cite{ref30}. Nor are LLM judgments independent ground truth for systems they helped build: LLM assessors agree more with each other than with humans and favor LLM-based systems~\cite{frobe2025llm}, can be misled by query-term overlap~\cite{alaofi2024llm}, and become circular when reused for evaluation~\cite{clarke2025llm,soboroff2025dont,dietz2025principles}. In product search, domain-adapted LLMs consistently outperform generic prompting by leveraging large collections of human relevance labels~\cite{ref31}. Recent industrial studies further demonstrate that LLMs can produce high-quality query-product relevance judgments through domain-specific prompting, retrieval-augmented context, and chain-of-thought reasoning, substantially reducing the cost of manual annotation while maintaining strong agreement with human assessors~\cite{ref32,ref33,ref34}. Industrial deployments at Pinterest further show that LLM-generated relevance labels can be effectively combined with semi-supervised learning to improve production search systems at scale~\cite{ref35}. More recently, integrated relevance frameworks such as LREF combine supervised fine-tuning, reasoning, and preference optimization to further improve LLM-based relevance modeling for e-commerce search~\cite{ref36}. LLMs have also been explored as reranking models and ranking teachers, where instruction distillation and LLM-generated rankings substantially reduce inference cost while maintaining ranking quality~\cite{ref37,ref38,ref39,ref40}. While prior systems such as Pinterest~\cite{ref35} leverage LLM supervision and visual representations, our work differs in its asymmetric online architecture: by computing multimodal cross-attention between text and image tokens offline and caching the fused listing vector in a feature store, we achieve rich multimodal representation quality while satisfying strict real-time online latency via efficient query-listing representation matching.

\textbf{Knowledge Distillation for Efficient Ranking.} Knowledge distillation has become the dominant approach for transferring expressive ranking models into efficient online retrievers. Early work introduced objectives such as Margin-MSE and cross-architecture distillation~\cite{ref41}, while subsequent studies demonstrated that transferring both language understanding and ranking knowledge yields stronger students than distilling prediction scores alone~\cite{ref42}. Industrial systems such as BERT2DNN~\cite{ref43} and ReprBERT~\cite{ref44} further established large-scale pseudo-labeling as an effective solution for training efficient product-search models.

More recently, LLMs have become teachers for retrieval models. Recent studies combine pointwise and pairwise objectives~\cite{ref45}, distill billion-parameter LLMs into production BERT rankers~\cite{ref46}, or transfer richer supervision including reasoning traces, attribute-level explanations, and synthetic training examples~\cite{ref47,ref48}. Our work builds upon this direction by combining human-aligned multimodal LLM annotation with multimodal teacher-student distillation, enabling efficient deployment of semantic relevance models in a large-scale two-sided marketplace.

\section{Methods}

\subsection{Overview}

We frame relevance modeling as a three-class classification task: \textit{Relevant}, \textit{Partially Relevant}, and \textit{Irrelevant}. We adopted a three-class formulation to balance annotation consistency for human experts in a highly subjective domain with operational utility for search serving. In particular, a three-class system provides sufficient granularity for candidate retrieval filtering (e.g., removing semantically irrelevant items) while maintaining high inter-annotator agreement. Table~\ref{tab:def} summarizes these category definitions. Based on this definition and a detailed annotation guideline, we gather a golden dataset of human relevance judgments. This data is later used as the evaluation data for our relevance models.

\begin{table*}[t]
  \caption{Relevance category definitions}
  \label{tab:def}
  \centering
  \renewcommand{\arraystretch}{1.0}
  \begin{tabular}{p{0.18\textwidth}p{0.74\textwidth}}
    \toprule
    Relevance category & Definition \\
    \midrule
    Relevant & A listing is fully relevant when it matches all essential parts of the user’s query, including exact brands, fandoms, materials, sizing, and intended format, based on true query meaning. Some descriptive terms may be interpreted leniently, but no core or explicitly stated requirement can be missing or substituted. \\
    Partially relevant & A listing is partially relevant when it matches some, but not all, parts of the query, or is broadly related in theme, fandom, or descriptors without being a full match. This includes near-matches missing specific attributes, listings with incomplete information, or items that function as related complements or substitutes rather than exact results. \\
    Irrelevant & A listing is irrelevant when it has no meaningful or reasonable connection to the user’s query after accounting for proper nouns and intent. This includes completely unrelated items or cases where shared words are coincidental but refer to different meanings or entities. \\
    \bottomrule
  \end{tabular}
\end{table*}

Our modeling approach consists of three main components: (1) aligning a large LLM annotator with human judgments on the gold dataset described above, (2) fine-tuning a smaller LLM on training data generated by the annotator, and (3) distilling knowledge from this smaller LLM, which serves as the teacher, into a lightweight multi-tower embedding-based student for online deployment.

\subsection{LLM annotator}

The LLM annotator serves as the foundation of our relevance labeling pipeline. We evaluate it against human-labeled data to assess its alignment with internal relevance definitions. Once aligned with expert judgments, the annotator can scale the labeling process used to train downstream teacher and student models. We built the annotator on the LangGraph framework, which supports modular composition, observability, and reproducible experimentation.

\textit{Model.} The annotator is driven by OpenAI's o3 reasoning model, accessed through Etsy's internal LiteLLM gateway. Each query-listing pair is classified into one of the three relevance labels, together with a natural-language rationale. 

\textit{Prompt and chain-of-thought design.} We combine three prompting strategies:
\begin{enumerate}
  \item Few-shot prompting: We embed a small set of 20 manually curated query-listing examples in the system prompt. These examples are chosen to reflect internal relevance definitions and ground the model within Etsy's niche inventory, and are disjoint from the golden set (Section~4.1).
  \item Chain-of-thought reasoning: The system prompt specifies an explicit four-step procedure: understand the query intent; enumerate the requested features over a fixed set of aspects (brand, theme/fandom, color, material, style, motif, size, occasion, customization, technique, recipient, etc.); characterize the product over the same aspects; and assign a label using the match rule (all aspects match: relevant; none match: irrelevant; otherwise: partially relevant). The output schema requires the model to emit its rationale before the label, allowing the reasoning to condition the decision. These structured rationales support alignment with expert judgments and provide distillation signals beyond the relevance label alone.
  \item Self-consistency: For each annotation pair, multiple reasoning traces and labels are generated. A majority vote across the output labels is used to determine the final label assignment. This process improves stability, reduces variance, and enhances overall alignment with human judgments.
\end{enumerate}

\begin{figure}[t]
  \centering
  \includegraphics[width=0.95\linewidth]{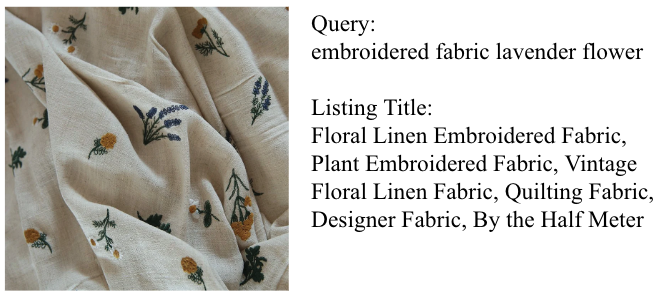}
  \caption{Example demonstrating the value of image information for relevance labeling. For the query ``embroidered fabric lavender flower'', the listing title alone is ambiguous, while the primary image clearly shows lavender motifs, enabling a more accurate relevance judgment. \textit{This listing (credit to Etsy shop glrlinstitute) is for illustrative purposes only.}}
  \Description{Product image showing embroidered lavender flower motifs on fabric.}
  \label{fig:lavender}
  \vspace{-0.8em}
\end{figure}

\textit{Richer listing context.} We found that providing annotators with richer listing context beyond the product title significantly improves relevance labeling performance. We extend listing context along two dimensions: image information, capturing the primary listing image, and extended textual information, including descriptions, variations, tags, and reviews. As illustrated in Figure \ref{fig:lavender}, this additional context helps resolve ambiguities that are difficult to disambiguate from text alone, enabling the model to better capture subtle semantic differences between queries and listings and leading to more accurate, context-aware relevance judgments.

\subsection{Offline teacher}

The intermediate teacher reflects two production needs: offline experiment analysis and monitoring (Section~3.5) need a strong model at a scale where large reasoning models are too costly, while online scoring needs an extremely efficient one. The teacher also provides the soft distributions for the student's KL-based distillation stage (Section~3.4.2), which the annotator's discrete labels cannot.

Training data consists of hundreds of thousands of query--listing pairs $(q, l)$ with labels in $\{\text{relevant}, \text{partial}, \text{irrelevant}\}$. Relevant and partially relevant pairs are sampled from search impressions and engagement events. Irrelevant pairs are drawn from the tail of retrieved candidates that did not attract engagement, approximating irrelevant results under real search conditions. Engagement signals are used solely for candidate sampling, not as supervision.

Each sampled pair is passed through the LLM annotator, which produces the supervision label $\hat{r}$ according to internal relevance definitions. Each example is templated as a natural-language prompt that combines the query, listing text, and primary listing image. As with the LLM annotator, the prompt includes multiple textual fields that provide context beyond the title. The primary listing image is encoded as visual tokens ($T \approx 100\text{--}150$ to balance fidelity and throughput). We use Qwen3-VL-4B as the multimodal backbone for joint text and image encoding and inference.

The model is trained with a causal language modeling objective. During training, it autoregressively predicts each completion token conditioned on the prompt. We consider two targets for incorporating the annotator's rationales: a pre-label rationale sequence, which places the rationale before the label ($[z; r]$), and a post-label rationale sequence, which places the label before the rationale ($[r; z]$). We train with the post-label format for inference efficiency (Section~4.5 compares the two), including rationales during training but decoding only the first token (the label) at inference, so the rationale serves only as auxiliary training supervision.

\subsection{Online student}

The student model is distilled from the offline teacher model and optimized for real-time semantic relevance inference in Etsy’s search stack. It is designed to meet strict latency constraints while preserving alignment with human-annotated relevance judgments. In production, the model achieves a p90 latency below 25 ms, enabling synchronous scoring during search.

\vspace{-0.5em}
\subsubsection{Model Architecture}

We implemented a three-tower student architecture consisting of separate query, listing metadata, and image information encoders. To balance accuracy with strict latency requirements, each tower is based on a DistilBERT encoder~\cite{ref49} followed by an MLP classification head. All components are jointly fine-tuned during training.

\begin{itemize}
  \item Query tower: takes as input the raw user query.
  \item Listing tower: encodes structured and unstructured listing information, including the listing title, taxonomy path, likelihood score of digital/physical, listing attributes, and embeddings generated by internal models.
  \item Image tower: processes image-related information, including LLM-generated image descriptions and image embeddings produced by internal vision models.
\end{itemize}

Each tower creates a hidden representation of the sequence, with a hidden dimension of 768. Listing text and image embeddings generated by internal models (respectively $v_L, v_I \in \mathbb{R}^{D_v}$) are combined within the image and listing hidden representations from the DistilBERT encoders. We project $v_L$ and $v_I$ into the hidden dimension $D$ and add them directly to the $[CLS]$ sequence token (position 0) of the sequence representations from the encoders $H_L \in \mathbb{R}^{B \times S_L \times D}$ from the listing text encoder and $H_I \in \mathbb{R}^{B \times S_I \times D}$ from the listing image encoder:
\begin{equation}
H_{L}[:, 0, :] \leftarrow H_{L}[:, 0, :] + W_{L} v_L, \quad H_{I}[:, 0, :] \leftarrow H_{I}[:, 0, :] + W_{I} v_I\,,
\end{equation}
where $W_L, W_I \in \mathbb{R}^{D \times D_v}$ are learned linear projections. Next, to integrate multimodal listing context, the modified listing token sequence $H_L$ performs multi-head cross-attention over the image token sequence $H_I$, where $H_L$ serves as the Query ($Q$), and $H_I$ serves as the Key ($K$) and Value ($V$):
\begin{equation}
\text{Attention}(Q, K, V) = \text{softmax}\left(\frac{Q K^T}{\sqrt{d_k}}\right) V\,,
\end{equation}
\begin{equation}
\tilde{H}_L = \text{MultiHead}(Q = H_L, K = H_I, V = H_I)\,.
\end{equation}
The output sequence $\tilde{H}_L$ is residually added to $H_L$ before mean-pooling into a unified $D$-dimensional listing embedding $e_{\text{listing}}$.
The fused listing embedding $e_{\text{listing}}$ is subsequently combined with the query text embedding $e_{\text{query}}$ using an element-wise Hadamard product.
This step explicitly models feature-level interaction between the user query and the multimodal listing while avoiding the quadratic computational complexity $\mathcal{O}(S^2)$ and operationally prohibitive latency of running full joint cross-attention across all three inputs simultaneously online.

\begin{figure*}[t]
\centering
\includegraphics[width=0.78\textwidth]{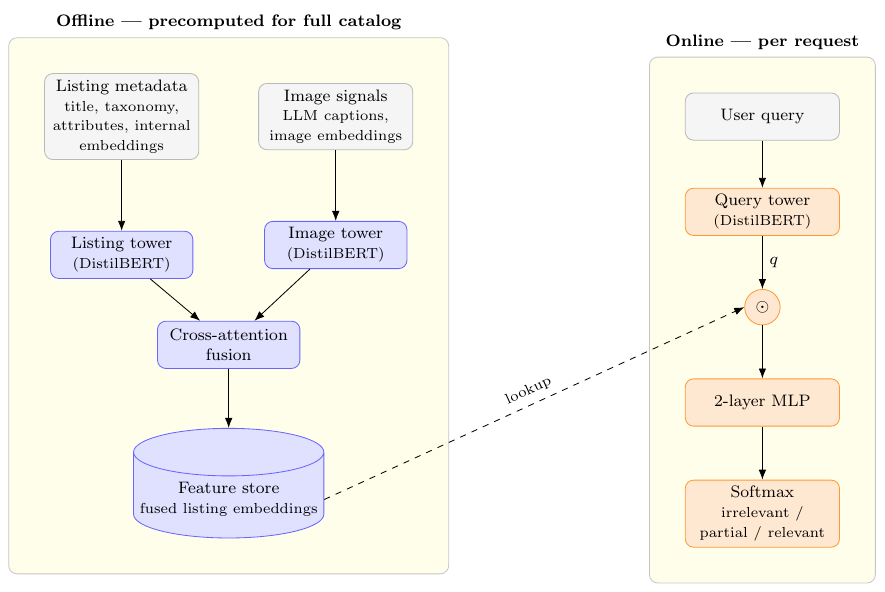}
\vspace{-1em}
\caption{Online student architecture. Blue blocks depend only on listing content and are precomputed offline for the full catalog and cached in a feature store; orange blocks run online per request. At serving time only the query tower, the element-wise interaction ($\odot$), and the classification head are executed.}
\Description{Online student architecture separating the offline listing and image towers, cross-attention fusion, and feature store from the online query tower and classification components.}
\label{fig:student}
\end{figure*}

We explored alternative fusion mechanisms to combine the embeddings from each tower before passing them to the MLP classifier, under the constraint of low-latency online inference:
\begin{itemize}
  \item \textbf{Hadamard Fusion:} Computes the element-wise product between the query, listing, and image embeddings to model direct feature-level interactions.
  \item \textbf{Pairwise Interaction Fusion:} Inspired by established e-commerce relevance models~\cite{ref3}, this method concatenates pairwise statistics (element-wise maximum, difference, and sum) for the query--listing and query--image pairs:

\begin{equation}
f_{\text{pw}} = [\max(q, l) \parallel (q - l) \parallel (q + l) \parallel \max(q, i) \parallel (q - i) \parallel (q + i)]\,,
\end{equation}
where $q$, $l$, and $i$ denote the query, listing, and image embeddings, respectively.

  \item \textbf{Cross-Attention + Hadamard:} Our production architecture (see Figure~\ref{fig:student}) first applies a cross-attention mechanism between listing and image embeddings to produce a unified multimodal listing representation. This fused embedding is then combined with the query embedding via an element-wise product.
\end{itemize}

We compare these mechanisms in Section~4.7.

The joint embedding is passed to a two-layer perceptron, which outputs a probability distribution over our three semantic relevance classes: irrelevant, partially relevant, and relevant. The full architecture is represented in Figure \ref{fig:student}.

\subsubsection{Training and Distillation Strategy}

The student model is trained using a two-stage response-based distillation process, which transfers knowledge from the LLM-based supervisors by matching their output labels and predicted probability distributions. In the first stage, it is trained on the high-quality dataset labeled by the LLM annotator. This dataset provides accurate but discrete relevance labels, so we use standard cross-entropy loss.

\begin{equation}
\mathcal{L} = -\sum_{k=1}^{K} y_k \log(p_k)\,.
\end{equation}

In the second stage, the student is further trained on a large-scale dataset consisting of millions of query--listing pairs annotated by the teacher model. For this stage, we employ Kullback--Leibler (KL) divergence between the teacher’s predicted relevance distribution $P$ and the student’s output distribution $Q$, enabling more effective knowledge distillation. Empirically, KL-based distillation significantly outperforms cross-entropy training on hard teacher labels.

\begin{equation}
D_{\text{KL}}(P \parallel Q) = \sum_{x \in \mathcal{X}} P(x) \log \left( \frac{P(x)}{Q(x)} \right)\,.
\end{equation}

To preserve the signal learned from the LLM-annotated dataset, a smaller learning rate is used during the second stage. Additionally, the classification head is trained with a higher learning rate than the encoder layers, as the pre-trained DistilBERT encoders require smaller gradient updates. This strategy improves training stability and convergence.

Given the strong class imbalance in the training data (approximately 4\% irrelevant, 30\% partially relevant, 66\% fully relevant), class weighting is applied during loss computation to ensure effective learning across all relevance classes.

\subsubsection{Serving and Deployment}

Meeting real-time latency is a central constraint for the student model, and the multi-tower design is what makes it feasible. Unlike an interaction-based (cross-encoder) model, which must jointly encode every query--listing pair online, the listing and image towers, along with their cross-attention fusion, depend only on listing content. We therefore precompute these representations offline for the full catalog and cache the fused listing embeddings in an internal feature store. We also select the student design with deployment efficiency in mind: the chosen fusion strategy allows the multimodal listing-side interaction to be completed offline and requires only a single fused listing embedding to be stored and retrieved at serving time, while query-side features are omitted because they do not improve quality enough to justify the additional online feature-retrieval and encoding cost.

At serving time, only the lightweight query tower, the element-wise query--listing interaction, and the classification head are executed per request (Figure~\ref{fig:student}). In production, this online path is further optimized through request-level query reuse, mixed-precision inference, and TensorRT-based compilation, which together reduce predictor latency while preserving the representation-based architecture needed for real-time deployment.

Student model inference has a median latency of roughly 20~ms, and end-to-end relevance scoring, including feature retrieval and serialization, stays under 250~ms at p90, well within the search latency budget. In production, the student model sustains on the order of 60K requests per second (roughly 1.5M query--listing pairs per second) across roughly 100 NVIDIA T4 GPUs, with listings scored pointwise in batches of 25 pairs per request and dynamic batching handled by an optimized GPU serving stack.

\vspace{-0.5em}
\subsection{Application of the Models in the Etsy Search Stack}

Within the Etsy search stack, the offline teacher model provides proxy labels that support a range of evaluation and monitoring workflows. It underpins daily search relevance metrics, which are tracked at the category level to ensure that semantic relevance does not degrade across the system. The model also labels traffic for ongoing search experiments, enabling measurement of how different variants affect semantic relevance. Finally, it is used in offline ranking evaluations to identify relevance improvements or regressions before a new ranker is promoted to online experimentation.

The primary use case of the student model is online filtering between the retrieval and ranking stages, where retrieved candidates predicted as irrelevant are removed. Irrelevance thresholds are defined through offline analysis and applied to both organic search and ads. In addition, the student model’s relevance scores are used as features in the ranking model and to weigh query--listing pairs in its training loss.

\section{Offline Experiments}

To provide clear boundaries between evaluation signals, we categorize our empirical findings into two distinct evaluation tiers:
\begin{enumerate}
  \item \textbf{Human Alignment}: Assesses agreement between our models (LLM Annotator, Teacher, Student) and expert human judgments on the $1{,}792$-pair golden evaluation dataset.
  \item \textbf{Teacher-Proxy Alignment (Distillation Fidelity)}: Measures how accurately the lightweight student model approximates the fine-tuned teacher's predicted probability distributions across millions of unlabeled catalog pairs. This reflects distillation fidelity rather than direct human relevance gains.
\end{enumerate}

\subsection{Evaluation data and metrics}

While relevance judgments in creative marketplaces are inherently subjective, we focus on alignment with internally consistent expert definitions, which serve as a stable reference point for both evaluation and model calibration. We construct a gold evaluation dataset of 1,792 query--listing pairs with expert-annotated relevance labels. Data collection proceeds in three batches, with iterative refinements to the annotation guidelines and different sampling strategies.

Batch 1 contains 1095 pairs randomly sampled from search logs and pre-screened by a third-party vendor. To ensure label balance, we performed stratified sampling based on the vendor’s labels, yielding a roughly uniform distribution across relevant, partially relevant, and irrelevant classes. Each pair was independently annotated by three experts, achieving a Krippendorff’s alpha \cite{ref51} of 0.63.

For batches 2 and 3, each pair was annotated by two experts, with a third expert resolving disagreements. Batch 2 includes 403 challenging pairs selected where an in-house relevance model predicted partial relevance but the listing was ultimately purchased. This batch achieved a Krippendorff’s alpha of 0.66.

Batch 3 comprises 294 pairs constructed via another targeted sampling. We randomly sampled impressed queries and retrieved their first-page results. The LLM annotator was used to identify queries with 1) $\leq 60\%$ fully relevant listings on page one and 2) at least three partially relevant or irrelevant listings ranked above three fully relevant listings. For each such query, we selected the highest-ranked partially relevant/irrelevant listings and the lowest-ranked fully relevant listings. This batch achieved a Krippendorff’s alpha of 0.72.

The golden set is not used to train the teacher or student, though it was also used for annotator prompt development (Sections 4.2–4.3). While the golden evaluation dataset ($1{,}792$ pairs) was used to assess and guide LLM annotator prompt alignment (Sections~4.2--4.3), no parameters in the offline teacher or online student models were trained on these labels. Because creating a completely untouched human test split was constrained by the high cost of expert annotation in this niche domain, prompt tuning was guided by the golden set. To evaluate whether offline semantic gains translate into practical effectiveness, our online A/B experiments on live production traffic serve as an out-of-distribution evaluation of the pipeline's real-world behavioral utility.

Table \ref{tab:perf} reports the performance of the three models evaluated on the same human-annotated golden dataset. We report macro-averaged F1 as the primary metric, along with per-class F1 scores. Macro-F1 is particularly appropriate in our setting because all relevance classes are operationally important and are used individually in downstream decisions (e.g., filtering based on irrelevance scores). In addition, given the class imbalance in the dataset, macro-averaging ensures that performance on minority classes is weighted equally and that both precision and recall are jointly accounted for.

The offline teacher model achieves performance close to that of the LLM annotator, with macro-averaged F1 scores of 0.714 and 0.730, respectively. The online student model attains a macro-averaged F1 score of 0.691, reflecting the trade-off between effectiveness and the strict latency constraints required for real-time serving.

\begin{table}[t]
  \caption{Model Performance on the Golden Dataset}
  \label{tab:perf}
  \centering
  \small
  \renewcommand{\arraystretch}{1.0}
  \setlength{\tabcolsep}{6pt}
  \begin{tabular}{@{}llSSS@{}}
    \toprule
    Eval. group & Metric & {LLM} & {Offline} & {Online} \\
                &        & {annotator} & {teacher} & {student} \\
    \midrule
    \multirow{3}{*}{Macro}
      & F1        & \bfseries 0.730 & 0.714 & 0.691 \\
      & Precision & 0.700 & 0.692 & 0.690 \\
      & Recall    & 0.789 & 0.752 & 0.694 \\

    \addlinespace[1pt]
    \multirow{3}{*}{Irrelevant}
      & F1        & \bfseries 0.625 & 0.621 & 0.586 \\
      & Precision & 0.500 & 0.531 & 0.589 \\
      & Recall    & 0.832 & 0.750 & 0.584 \\

    \addlinespace[1pt]
    \multirow{3}{*}{Partial rel.}
      & F1        & \bfseries 0.773 & 0.740 & 0.745 \\
      & Precision & 0.817 & 0.793 & 0.782 \\
      & Recall    & 0.732 & 0.693 & 0.710 \\

    \addlinespace[1pt]
    \multirow{3}{*}{Relevant}
      & F1        & \bfseries 0.792 & 0.782 & 0.741 \\
      & Precision & 0.783 & 0.753 & 0.700 \\
      & Recall    & 0.802 & 0.813 & 0.788 \\
    \bottomrule
  \end{tabular}
\end{table}

\subsection{LLM Annotator: Effect of Self-Consistency}

We evaluated the aligned LLM annotator on the expert-labeled golden dataset described in Section 4.1. The \textit{Single req.} and \textit{Majority of 3} columns of Table~\ref{tab:llm-ablation} evaluate the impact of self-consistency by comparing single-sample inference against majority voting over three independent samples. Majority voting improved macro F1 from 0.709 to 0.730, with the most pronounced gains observed in the Irrelevant and Partially Relevant classes. Performance on the Relevant class remains stable. These results suggest self-consistency primarily reduces prediction variance and stabilizes decisions on ambiguous examples. Majority voting was used as the default inference strategy for the LLM annotator.

\subsection{LLM Annotator: Prompt Ablation}

Table~\ref{tab:llm-ablation} reports annotation performance under different prompt configurations. The \textit{Full prompt} configuration achieved the strongest overall performance with a macro F1 of 0.730. Removing extended textual information (\textit{Without extended text}) reduced macro F1 to 0.722, primarily impacting the Irrelevant and Partially Relevant classes. Removing image information (\textit{Without image}) further reduced macro F1 to 0.716, with the largest degradation again observed for the Irrelevant class. These results suggest that extended textual context and visual information provide complementary signals for relevance assessment. In particular, richer context improves the annotator’s ability to reject weak matches and disambiguate borderline cases, while performance on the Relevant class remains robust across configurations.

\begin{table}[t]
  \caption{LLM Annotator Ablation Results}
  \label{tab:llm-ablation}
  \centering
  \footnotesize
  \renewcommand{\arraystretch}{1.15}
  \setlength{\tabcolsep}{4pt}
  \begin{tabular}{@{}llSSSS@{}}
    \toprule
    Eval. group & Metric & \multicolumn{1}{c}{\shortstack{Majority of 3\\Full prompt}} & {\shortstack{Single\\req.}} & {\shortstack{Without\\extended text}} & {\shortstack{Without\\image}} \\
    \midrule
    \multirow{3}{*}{Macro}
      & F1        & \bfseries 0.730 & 0.709 & 0.722 & 0.716 \\
      & Precision & 0.700 & 0.685 & 0.699 & 0.690 \\
      & Recall    & 0.789 & 0.756 & 0.765 & 0.769 \\

    \addlinespace[1pt]
    \multirow{3}{*}{Irrelevant}
      & F1        & \bfseries 0.625 & 0.572 & 0.601 & 0.582 \\
      & Precision & 0.500 & 0.472 & 0.508 & 0.468 \\
      & Recall    & 0.832 & 0.728 & 0.736 & 0.768 \\

    \addlinespace[1pt]
    \multirow{3}{*}{Partial rel.}
      & F1        & \bfseries 0.773 & 0.759 & 0.766 & 0.768 \\
      & Precision & 0.817 & 0.828 & 0.834 & 0.817 \\
      & Recall    & 0.732 & 0.701 & 0.707 & 0.724 \\

    \addlinespace[1pt]
    \multirow{3}{*}{Relevant}
      & F1        & 0.792 & \bfseries 0.794 & \bfseries 0.801 & 0.800 \\
      & Precision & 0.783 & 0.754 & 0.755 & 0.784 \\
      & Recall    & 0.802 & 0.839 & 0.851 & 0.816 \\
    \bottomrule
  \end{tabular}
\end{table}

Overall, the aligned LLM annotator demonstrates strong agreement with expert judgments. Self-consistency improves robustness, while extended textual and visual context contribute to more balanced relevance classification. Based on these results, we adopt the full prompt with self-consistent inference and use the LLM annotator as the primary supervision source for training both the offline teacher and the online student models.

\subsection{Offline Teacher: Effect of Image Information}

We evaluated the offline teacher model trained on LLM-annotated data using the same golden evaluation dataset and metrics described in Section 4.1. The teacher is evaluated as a three-class relevance classifier, and we report macro-averaged F1 together with per-class F1 scores.

As shown in the \textit{Without image} and \textit{With image} columns of Table~\ref{tab:teacher-ablation}, incorporating image features improved macro F1 from 0.690 to 0.714, with consistent gains across all relevance classes. The most pronounced improvements are observed for the Irrelevant and Partially Relevant classes, mirroring the pattern observed for the LLM annotator and confirming that visual signals consistently help both models better handle weak matches and borderline cases. Performance on the Relevant class also improved, suggesting that images contribute positively to overall semantic understanding.

\subsection{Offline Teacher: Effect of Rationale Supervision}

The \textit{No rationale} and \textit{Pre-label rationale} columns of Table~\ref{tab:teacher-ablation} evaluate different training targets for incorporating rationales from the LLM annotator, compared to the best model (\textit{Post-label rationale}). Training without rationales yielded a macro F1 of 0.696. Including rationales improved macro F1 under both pre-label (0.712) and post-label (0.714) placements; the difference between placements is not statistically significant.

Gains from rationale supervision were most pronounced in the Irrelevant and Partially Relevant classes, suggesting that exposure to structured rationales helps the model better capture decision boundaries learned by the annotator. We use post-label rationales by default because they need only one decoded token at inference; since the rationale is never generated, this is auxiliary supervision, not inference-time reasoning.

\begin{table}[t]
  \caption{Offline Teacher Ablation Results}
  \label{tab:teacher-ablation}
  \centering
  \footnotesize
  \renewcommand{\arraystretch}{1.15}
  \setlength{\tabcolsep}{4pt}
  \begin{tabular}{@{}llSSSS@{}}
    \toprule
    Eval. group & Metric & \multicolumn{1}{c}{\shortstack{With image\\Post-label rationale}} & {\shortstack{Without\\image}} & {\shortstack{No\\rationale}} & {\shortstack{Pre-label\\rationale}} \\
    \midrule
    \multirow{3}{*}{Macro}
      & F1        & \bfseries 0.714 & 0.690 & 0.696 & 0.712 \\
      & Precision & 0.692 & 0.696 & 0.673 & 0.698 \\
      & Recall    & 0.752 & 0.697 & 0.745 & 0.745 \\

    \addlinespace[1pt]
    \multirow{3}{*}{Irrelevant}
      & F1        & \bfseries 0.621 & 0.575 & 0.597 & 0.617 \\
      & Precision & 0.531 & 0.507 & 0.492 & 0.523 \\
      & Recall    & 0.750 & 0.665 & 0.759 & 0.756 \\

    \addlinespace[1pt]
    \multirow{3}{*}{Partial rel.}
      & F1        & \bfseries 0.740 & 0.739 & 0.718 & 0.739 \\
      & Precision & 0.793 & 0.817 & 0.793 & 0.804 \\
      & Recall    & 0.693 & 0.675 & 0.656 & 0.684 \\

    \addlinespace[1pt]
    \multirow{3}{*}{Relevant}
      & F1        & \bfseries 0.782 & 0.757 & 0.775 & 0.780 \\
      & Precision & 0.753 & 0.763 & 0.734 & 0.766 \\
      & Recall    & 0.813 & 0.751 & 0.820 & 0.794 \\
    \bottomrule
  \end{tabular}
\end{table}

Overall, incorporating image information and rationale supervision consistently improves offline teacher performance. These components help the teacher better approximate the LLM annotator's judgments and produce more balanced relevance classification. We therefore adopt the multimodal, post-label rationale configuration as the offline teacher used for downstream distillation and evaluation.

\subsection{Online Student: Effect of Image Information}

We evaluate the online student model using the same golden dataset and metrics applied to the offline teacher and LLM annotator. To accommodate input length constraints, incorporating image information requires a dedicated encoder. This addition allows the student to leverage visual signals present in the teacher supervision.

As shown in the \textit{Without image} and \textit{With image} columns of Table~\ref{tab:student-ablation}, the inclusion of the image tower improves the macro-averaged F1 score by +0.9\% on the human-annotated golden dataset, with the most significant gains observed in distinguishing the irrelevant and relevant classes. Interestingly, the larger teacher model exhibits a broader performance boost (+3.4\%) from visual features on the same dataset (Table~\ref{tab:teacher-ablation}). This suggests that while the lightweight student benefits from dedicated visual encoding, its capacity constraints make it more challenging to fully exploit multimodal features compared to the larger teacher backbone.

The \textit{Teacher eval.} row evaluates the student models against a larger sample of teacher inferences as silver labels. Because these silver labels originate from the teacher model itself, this metric evaluates distillation fidelity and student-teacher alignment at scale rather than direct human-perceived relevance gains. Under this teacher-proxy evaluation, the Macro F1 score remains neutral at $0.792$ both with and without visual inputs. This indicates that while visual features yield measurable gains when evaluated directly against expert human ground truth, teacher-proxy distillation fidelity at scale is driven primarily by textual alignment, maintaining high student-teacher agreement across millions of catalog listings regardless of the image tower.

\subsection{Online Student: Fusion Strategies}

We compare the fusion mechanisms described in Section 3.4.1 under identical training and evaluation settings. Results are shown in the fusion strategy columns of Table~\ref{tab:student-ablation} (\textit{Hadamard fusion} and \textit{Pair-wise fusion}), compared to the best configuration (\textit{Cross-attn.+Had. fusion}). Cross-attention followed by Hadamard fusion achieves the strongest performance, improving the macro-averaged F1 by +3.4\% over pair-wise fusion and +0.3\% over simple Hadamard fusion.

To evaluate distillation fidelity and student-teacher alignment across a broader catalog distribution, we evaluated the models against a larger silver dataset of teacher inferences (\textit{Teacher eval.} row). In this setting, the cross-attention approach maintained its lead, showing an improvement of +0.9\% over Hadamard fusion. This consistency across both human labels and teacher-proxy labels increases our confidence in the strategy. These results indicate that integrating multimodal listing information prior to query interaction yields more effective representations than direct pairwise feature interactions, while remaining compatible with strict online latency constraints.

\begin{table}[t]
  \caption{Online Student Ablation Results}
  \label{tab:student-ablation}
  \centering
  \footnotesize
  \renewcommand{\arraystretch}{1.15}
  \setlength{\tabcolsep}{2pt}
  \begin{tabular}{@{}llSSSS@{}}
    \toprule
    Eval. group & Metric & \multicolumn{1}{c}{\shortstack{With image\\Cross-attn.+Had. fusion}} & {\shortstack{Without\\image}} & {\shortstack{Hadamard\\fusion}} & {\shortstack{Pair-wise\\fusion}} \\
    \midrule
    \multirow{3}{*}{Macro}
      & F1        & \bfseries 0.691 & 0.685 & 0.689 & 0.668 \\
      & Precision & 0.690 & 0.674 & 0.678 & 0.649 \\
      & Recall    & 0.694 & 0.697 & 0.704 & 0.696 \\

    \addlinespace[1pt]
    \multirow{3}{*}{Irrelevant}
      & F1        & 0.586 & 0.564 & \bfseries 0.590 & 0.568 \\
      & Precision & 0.589 & 0.560 & 0.552 & 0.497 \\
      & Recall    & 0.584 & 0.632 & 0.632 & 0.664 \\

    \addlinespace[1pt]
    \multirow{3}{*}{Partial rel.}
      & F1        & \bfseries 0.745 & 0.736 & 0.738 & 0.717 \\
      & Precision & 0.782 & 0.763 & 0.776 & 0.751 \\
      & Recall    & 0.710 & 0.711 & 0.703 & 0.686 \\

    \addlinespace[1pt]
    \multirow{3}{*}{Relevant}
      & F1        & \bfseries 0.741 & 0.723 & 0.740 & 0.718 \\
      & Precision & 0.700 & 0.700 & 0.706 & 0.699 \\
      & Recall    & 0.788 & 0.748 & 0.778 & 0.738 \\

    \addlinespace[1pt]
    \multirow{1}{*}{Teacher eval.}
      & Macro F1  & \bfseries 0.792 & 0.792 & 0.785 & 0.790 \\
    \bottomrule
  \end{tabular}
\end{table}

\section{Online Experiments}

To evaluate real-world impact of the student model beyond proxy teacher metrics, we measure Behavioral Utility through randomized online A/B testing within our production search stack across two deployment stages: as a retrieval-stage filter for search queries, and as a feature signal in the downstream Ads ranker.
For retrieval filtering, the model was deployed between candidate retrieval and ranking to remove semantically irrelevant listings. Thresholds were set to maximize irrelevant listing removal while keeping overall candidate suppression low. We ran separate filtering experiments for U.S. and international organic search (9 days each) and for Ads (8 days), each exposed to 100\% of eligible traffic, with users randomly assigned 50/50 at the browser level to either the control (baseline retrieval pipeline) or the treatment (retrieval augmented with the new student model).
The primary evaluation metric was post-retrieval semantic relevance across the top 3 search pages, measured by the proportion of candidates flagged as Irrelevant by the teacher model. Because the student is distilled from the teacher, this metric measures agreement with the teacher rather than human-judged relevance; the behavioral metrics below provide the independent signal. Deployed as a retrieval filter, the student model significantly reduced irrelevant listings in organic search, by 7.2\% relative on U.S. traffic and 11\% on international traffic ($p < 0.001$), and on page 1 of Ads, by 17\% relative ($p = 0.008$). This candidate filtering reduced search friction, which correlated with customer engagement gains, yielding a +0.67\% lift in Ads conversion rate (CVR) ($p = 0.01$). Building on these retrieval filtering gains, we evaluated passing the student model's semantic relevance scores directly as features into the downstream Ads ranker. In a separate 11-day online experiment exposed to 100\% of eligible traffic (randomized 50/50 at the browser level), this feature-level alignment yielded statistically significant commercial improvements: overall Gross Merchandise Sales (GMS) increased by +0.45\% ($p = 0.024$) and Ads CVR increased by +0.47\% ($p = 0.018$), while all other tracked platform guardrail metrics remained neutral or positive.
Together, these findings demonstrate a clear full-funnel value proposition: filtering out low-relevance candidates early in the funnel protects the user experience, while leveraging semantic scoring in downstream re-ranking actively accelerates commercial discovery and sitewide conversion at scale.

\section{Conclusion}

In this work, we present a multi-stage modeling framework for semantic relevance in e-commerce search that complements engagement-based ranking signals with explicit, human-aligned semantic supervision. By aligning a large language model to expert relevance judgments, we enable scalable and consistent relevance annotation in a highly subjective marketplace such as Etsy. The aligned LLM serves as the foundation for training a multimodal teacher model and a low-latency student model suitable for real-time deployment.

Through offline and online evaluations, we show that multimodal inputs, particularly visual information, and rationale supervision improve relevance classification, especially for distinguishing borderline and irrelevant results. When deployed in production, the distilled student model reduces the proportion of irrelevant listings in live search traffic, demonstrating that semantic understanding from complex multimodal LLMs can be effectively transferred into efficient models with real-world impact. We believe this work illustrates a practical path for integrating LLMs into relevance modeling pipelines while meeting the scalability and latency requirements of large search systems.

\subsection*{Limitations}
Our online relevance metric comes from the same teacher that supervises the student, so it measures agreement with the teacher rather than human-perceived relevance; LLM judges can favor similar models and fail in ways that aggregate agreement hides~\cite{clarke2025llm,soboroff2025dont,dietz2025principles,frobe2025llm,alaofi2024llm}. We did not have blind human assessors judge A/B results, which we leave to future work; the behavioral outcomes are teacher-independent but measure business utility, not relevance. Offline, because expert annotation in this domain is highly costly, the golden evaluation set was also used during annotator prompt iteration rather than maintaining a completely untouched test split. Furthermore, while self-consistency sampling reduces annotator prediction variance, it does not eliminate systematic model biases shared across samples. Finally, while shifting from engagement signals to semantic filtering aims to reduce popularity bias and support long-tail discovery, we did not explicitly measure seller-side outcomes (e.g., impression equity across shops) during these A/B tests, leaving long-term marketplace-wide seller dynamics to future study.

\begin{acks}
This work was a collaborative effort across Etsy's Search, ML Enablement, and Merchandising teams. We thank Jugal Gala, Taylor Hunt, and Liz Mikolaj for contributions to data development and annotation, and Grant Sherrick, Kaushik Bekal, Haoming Chen, Patrick Callier, Davis Kim, and Marcus Daly for application and deployment support. We are grateful to Julia Zhou, Willy Huang, and Argie Angeleas for product leadership, and to Yinlin Fu and Xiaoting Zhao for engineering leadership. We also thank our ML Enablement partners Ari Carter, Stan Schwertly, Shreya Agarwal, K Ogilvie, and Marvin Wang, as well as our cross-team collaborators Will Beckman, Karl Yokono, Audrey Chen, Heather Campbell, David Le, and Khadeeja Din. Finally, we acknowledge early contributions from Ethan Benjamin, Cung Tran, Maggie Matsui, Jack Gammack, Yogeeta Chatoredussy, Austin Clapp, Benjamin Russell, and Khaled Jabr.
\end{acks}

\bibliographystyle{ACM-Reference-Format}
\bibliography{refs_v2}

\end{document}